\documentclass[amsmath, amssymb, amsfonts, twocolumn, prl, 10pt]{revtex4-1}
\usepackage{bbold}
\usepackage{tikz, adjustbox}
\usepackage{graphicx}
\usepackage{enumerate}
\usepackage{natbib}

\newcommand{\nicesection}[1]{
\vspace{0em}
\begin{center}
\noindent\textbf{#1}
\end{center}
\vspace{0em}
}
\newcommand{\p}{\partial}
\newcommand{\dd}{\mathrm{d}}

\begin{document}

\title{Non-Lorentzian Regimes in the AdS/CFT Correspondence}

\author{Stefano Baiguera${}^{1,2}$}
\email{stefano.baiguera@fysik.su.se}
\author{Troels Harmark${}^{1,3}$} 
\email{harmark@nbi.ku.dk}
\author{Yang Lei${}^{4}$}
\email{leiyang@suda.edu.cn} 
\author{Dawid Maskalaniec${}^{5}$} 
\email{dawid\_maskalaniec@berkeley.edu}
\author{Ziqi Yan${}^{1,3}$ \smallskip\smallskip}
\email{ziqi.yan@nbi.ku.dk \smallskip\smallskip}

\affiliation{\smallskip%
${}^1$Nordita, KTH Royal Institute of Technology and Stockholm University,
Hannes Alfv\'{e}ns v\"{a}g 12, SE-106 91 Stockholm, Sweden
\smallskip\\
${}^2$\mbox{The Oskar Klein Centre and Department of Physics, Stockholm University,} \\ AlbaNova, 106 91
Stockholm, Sweden \smallskip  \\
${}^3$\mbox{Center of Gravity, The Niels Bohr Institute, Copenhagen University,} \\  Blegdamsvej 17,
DK-2100 Copenhagen \O, Denmark \smallskip
\\
${}^4$\mbox{Institute for Quantum Science, School of Physical Science and Technology,} \\ Soochow University, No.1 Shizi Street, Suzhou, China \smallskip \\
${}^5$Leinweber Institute for Theoretical Physics and Department of Physics, \\ \text{University of California, Berkeley,~California 94720, U.S.A.}\smallskip
}

\begin{abstract}
We analyze near-BPS regimes of the AdS/CFT correspondence and 
show how non-Lorentzian geometry naturally arises. This is related to the BPS nature of the Maldacena limit. 
In particular, the 10D target space geometry near the conformal boundary in the classical gravity regime is described by a 3-brane generalization of the Newton-Cartan formalism. 
We analyze the non-Lorentzian behavior of supergravity in this far zone using Sen's IIB action motivated by string field theory. 
On the Poincar\'{e} patch, sending static probe D3-branes to the conformal boundary keeps the near-BPS excitations, captured by $\mathcal{N}=4$ super Yang-Mills.
On global AdS, in contrast, static probe D3-branes develop a confining potential close to the conformal boundary. 
This confining potential is compensated by turning on brane rotation on the 5-sphere. 
The gapless modes are captured by Spin Matrix Theories that are non-relativistic quantum mechanical systems describing near-BPS corners of $\mathcal{N} = 4$ super Yang-Mills on a 3-sphere.   
\end{abstract}

\maketitle

The renowned AdS/CFT correspondence between type IIB superstring theory on AdS$_5\times S^5$ and $\mathcal{N}=4$ super Yang-Mills (SYM) theory is so far the best understood realization of the holographic principle. As it stands, this is a holographic duality between strings on a relativistic target space and a relativistic quantum field theory.

AdS/CFT was motivated by the Maldacena limit of $N$ D3-branes~\cite{Maldacena:1997re}. At finite $N$, the Maldacena limit is tied to 10D non-Lorentzian geometry, which can be detected by probe D3-branes~\cite{Blair:2024aqz}: the square-root form of the (non-abelian) Dirac-Born-Infeld (DBI) action reduces to be quadratic in derivatives, resembling how the dispersion relation of a relativistic particle becomes quadratic at low velocity. This implies that the D3-branes probe a non-Lorentzian geometry, admitting Galilei-like boosts mapping the 6 transverse directions to the 4 longitudinal D3-brane directions. Promoting the Maldacena limit to be applied to the full type IIB superstring theory, we are naturally led to a non-Lorentzian quantum gravity.

At large $N$, the D3-branes backreact and deform the non-Lorentzian geometry to AdS$_5\times S^5$. This motivates the question whether any non-Lorentzian physics at finite $N$ survives in the holographic setup at large $N$. In this Letter we reveal the hidden non-Lorentzian features of type IIB superstring theory on AdS$_5 \times S^5$. We show that the non-Lorentzian geometry emerges for probes close to the conformal boundary, corresponding to a large energy scale on the gauge theory side. 

On the Poincar\'{e} patch, this non-Lorentzian regime coincides with the recent proposal in~\cite{Maskalaniec:2026vlk}.  
Similar non-Lorentzian behaviors also arise when we are close to the conformal boundary of global AdS, but now static probe D3-branes experience a confining potential. In contrast, rotating D3-branes with a fine-tuned angular momentum compensate this confining potential, allowing them to probe the conformal boundary, with the dynamics on the brane described by $\mathcal{N} = 4$ SYM on a 3-sphere with critical chemical potentials. Near the BPS bound, the gapless modes of the D3-branes are captured by Spin Matrix Theory (SMT)~\cite{Harmark:2007px,Harmark:2014mpa,Harmark:2016cjq,Harmark:2017rpg,Harmark:2018cdl,Harmark:2026dry}, a non-relativistic quantum mechanical system of interacting matrix-valued spins 
\footnote{See \cite{Harmark:2008gm,Harmark:2019zkn,Harmark:2019upf,Baiguera:2020jgy,Baiguera:2020mgk,Harmark:2020vll,Baiguera:2021hky,Baiguera:2022pll,Bidussi:2023rfs,Auzzi:2026gan} for related further work on SMT limits of $\mathcal{N}=4$ SYM as well as the dual strings.}.
The ground states are described by (dual) giant gravitons.  

In this Letter we analyze these regimes of AdS${}_5$/CFT${}_4$ near the conformal boundary, for both the Poincar\'{e} patch of AdS~\footnote{The non-Lorentzian aspect of the limiting case at the conformal boundary of the Poincar\'{e} patch was studied in \emph{e.g.}~\cite{Blair:2024aqz}. In this Letter we will analyze the expansion near the conformal boundary and explain the relation to the previous studies.} and global AdS. The non-Lorentzian geometric aspects of AdS/CFT that we explore here are generic features associated with any decoupling limit zooming in on BPS objects in string theory and M-theory, intimately related to matrix theories for D-brane holography, as well as matrix/non-relativistic string theory for string soliton holography. See \emph{e.g.}~\cite{Harmark:2007px, Blair:2023noj, Gomis:2023eav, Guijosa:2023qym, Avila:2023aey, Lambert:2024uue, Lambert:2024yjk, Lambert:2024ncn, Blair:2024aqz, Harmark:2025ikv, Guijosa:2025mwh, Blair:2025prd, Maskalaniec:2026vlk, Kim:2026hpe, Harmark:2026dry} for recent studies.




\nicesection{Probing Poincar\'{e} Patch}

Consider the Poincar\'{e} patch of AdS${}_5 \times S^5$, with flat conformal boundary of AdS${}_5$\,. This 10D geometry arises from the near-horizon limit of curved spacetime from backreacting $N$ D3-branes. Denote the directions longitudinal to the brane as $x^\mu = (t, x^1, x^2, x^3)$\,. Define $r^2 = x_4^2 + \cdots + x_9^2$\,, the string coupling $g_\text{s}$\,, and $L^4 = g^{}_\text{s} N \, \ell_\text{s}^4 / \pi$\,, with $N$ the number of backreacted D3-branes. The 10D geometry is
\begin{align} \label{eq:adsg}
    \dd s^2 &= \tfrac{r^2}{L^2} \, \dd x^\mu \, \dd x_\mu + \tfrac{L^2}{r^2} \, \bigl( \dd r^2 + r^2 \, \dd \Omega^2_5 \bigr), 
        \qquad%
    e^\Phi = g^{}_\text{s}
    \,, \notag \\[2pt] 
    C^{}_4 &= \tfrac{r^4}{g^{}_\text{s} L^4} \, \dd t \wedge \dd x^1 \!\wedge \dd x^2 \!\wedge \dd x^3 + \text{magnetic dual}\,,
 \end{align}
with $\Phi$ the dilaton and $C_4$ the Ramond-Ramond (RR) 4-form. 
Weakly-coupled classical gravitational dynamics on this AdS geometry dominates in string theory when the following conditions are satisfied: 
(1)~curvature is small when measured in string units, \emph{i.e.}~$L \gg \ell_\text{s}$\,, with $\ell_\text{s}$ the string length; (2)~string loop corrections are suppressed, \emph{i.e.}~$g_\text{s} \ll 1$\,. These two conditions imply that $N \gg 1$ (and $g_\text{s} N \gg 1$)\,, which effectively scales down the Planck constant and thus suppresses any quantum gravity correction. Allowing a small but non-zero $g_\text{s}$\,, we are led to perturbative strings on the AdS geometry. 

Within this classical gravity regime, any physical process at a characteristic scale $\ell_\text{c} \sim L$, with $L$ the AdS scale, sees the relativistic AdS${}_5 \times S^5$ geometry. What about physical processes at extreme scales with a very large or small characteristic scale $\ell_\text{c}$? \emph{E.g.}~in the scattering between two stacks of probe D3-branes aligned in the longitudinal $x^\mu$ directions, the characteristic scale $\ell_\text{c}$ is the distance between the D3-branes, which is of the size $r$ in the AdS geometry~\eqref{eq:adsg}. We will see that, at extreme scales with very large (or small) $r$, the effective geometry becomes approximately non-Lorentzian. While the large $r$ regime is Galilei-like, which we focus on in this Letter, the small $r$ regime is Carroll-like~\cite{Maskalaniec:2026vlk, Blair:2025nno}. 

\vspace{0.5em}\noindent{\emph{\textbf{Galilei-Like regime.}}}
We zoom in on the large $r$ regime by first rescaling $r \rightarrow \omega \, r$ and then taking $\omega$ to be large. The AdS geometry~\eqref{eq:adsg} becomes
\begin{align} \label{eq:adsgrs}
\begin{split}
    \dd s^2 &= \omega^2 \tfrac{r^2}{L^2} \, \dd x^\mu \, \dd x_\mu + \tfrac{L^2}{r^2} \, \bigl( \dd r^2 + r^2 \, \dd \Omega^2_5 \bigr)\,, \\[2pt] 
    C^{}_4 &= \omega^4 \tfrac{r^4}{g^{}_\text{s} L^4} \, \dd t \wedge \dd x^1 \!\wedge \dd x^2 \!\wedge \dd x^3 + O(\omega^{2})\,,
\end{split}
\end{align}
with $e^\Phi = g^{}_\text{s}$\,. 
When $\omega$ is infinite, the metric is singular. This is reminiscent of the large speed of light limit of relativity, under which Newtonian physics is a good approximation. 
We use a single D3-brane to probe the underlying non-Lorentzian geometry in the large-$\omega$ regime. 

Consider a D3-brane aligned along $x^\mu$ on the curved background~\eqref{eq:adsgrs}, described by the action in static gauge,
\begin{align} \label{eq:sdt}
    S_\text{D3} & = - \frac{1}{g^{}_\text{s} \, \ell^4_\text{s}} \! \int \! \frac{\dd^4 x}{2\pi} \, \sqrt{- \det \! \left( \tfrac{\omega^2 \, r^2}{L^2} \, \eta^{}_{\mu\nu} \! + \tfrac{L^2}{r^2} \, e_{\mu\nu} \! + \ell_\text{s}^2 F_{\mu\nu} \right)} \notag \\
	& \quad\, + \frac{\omega^4}{g^{}_\text{s} \, \ell^4_\text{s}} \! \int \! \frac{\dd^4 x}{2\pi}  \, \frac{r^4}{L^4} + O\bigl(\omega^0\bigr)\,,
\end{align}
with $F_{\mu\nu}$ the U(1) gauge field strength on the brane and 
$e^{}_{\mu\nu} = \partial_\mu X^\text{M} \, \partial_\nu X^\text{N} \, e^{}_\text{MN}$\,, with $\text{M} = 0\,, \cdots\!, 9$ and 
$e^{}_\text{MN} \, \dd x^\text{M} \, \dd x^\text{N} = \dd r^2 + r^2 \, \dd \Omega_5^2$\,.
Here, $e^{}_\text{MN}$ is of rank 6 and $X^\text{M} = X^\text{M} (x)$ are the embedding coordinates in static gauge.  
Note that the $\omega^4$ contributions from the brane tension and charge exactly cancel each other, making it manifest that we zoom in on a BPS bound. Expanding for large $\omega$ gives
\begin{align} \label{eq:expst}
    S_\text{D3} = - \frac{\omega^2}{g^{}_\text{s} \, \ell^4_\text{s}} \int \frac{\dd^4 x}{4\pi} \, \p^{}_\mu X^\text{M} \, \p^{\mu}
X^\text{N} \, e^{}_\text{MN} + O(\omega^0)\,. 
\end{align}
The leading $O(\omega^2)$ term in the D3-brane action is a 4D sigma model on $S^5$ with radius $\langle r \rangle$, the vacuum expectation value (vev) at which the D3-brane is located.  Define the target space Cartesian coordinates $x^i$, $i = 4, \cdots, 9$ that are transverse to the brane, such that the associated embedding coordinates $X^i$ satisfy 
$\partial_\mu X^i \, \partial_\nu X^i = e^{}_{\mu\nu}$\,. Truncating~\eqref{eq:expst} at the leading $O(\omega^2)$ order, the action is invariant under a linear shift symmetry~\footnote{This resembles the Galileon symmetry in cosmology~\cite{Nicolis:2008in}, a special case of polynomial shift symmetry~\cite{Griffin:2013dfa}.}, 
\begin{equation} \label{eq:gbs}   
    \delta X^i = v^i{}_\mu \, x^\mu\,.
\end{equation}
From the 10D target space perspective, this is interpreted as a 3-brane generalization of Galilei boost, with $v^i{}_\mu$ the generalized boost velocity. In this sense, the D3-branes probe a 10D non-Lorentzian geometry at large $\omega$.

\vspace{0.5em}\noindent\textbf{\emph{Supergravity.}} To understand more general geometries that D3-branes can probe in the truncated theory, where the target space exhibits non-Lorentzian behaviors, we now generalize the reparametrization~\eqref{eq:adsgrs} to arbitrary background fields. Since there is \emph{no} 10D metric description in this non-Lorentzian regime, we need to use the vielbein formalism as in Newton-Cartan gravity~\cite{Hartong:2022lsy}. Defining the longitudinal vielbein to be $\tau^{}_\text{M}{}^\mu$ and the transverse vielbein $e^{}_\text{M}{}^i$, we generalize~\eqref{eq:adsgrs} to be
\begin{align} \label{eq:ta}
\begin{split}
	\dd s^2 &= \dd x^\text{M} \, \dd x^\text{N} \bigl( \omega^2 \, \tau^{}_\text{MN} + e^{}_\text{MN} \bigr)\,, 
		\qquad%
	e^\Phi = e^\varphi, \\[2pt] 
    C^{}_4 &= \omega^4 \, e^{-\varphi} \, \tau^0 \!\wedge \tau^1 \!\wedge \tau^2 \!\wedge \tau^3 + \omega^2 \, c^{}_4\,,
\end{split}
\end{align} 
with $\tau^{}_\text{MN} = \tau^{}_\text{M}{}^\mu \, \tau^{}_\text{N}{}^\nu \, \eta^{}_{\mu\nu}$ and $e^{}_\text{MN} = e^{}_\text{M}{}^i \, e^{}_\text{N}{}^i$ degenerate in 10D, and $\varphi$ and $c^{}_4$ parametrizing the dilaton and RR 4-form, respectively, in the resulting non-Lorentzian theory. 
The Galilei-like boost~\eqref{eq:gbs} is covariantized to be
\begin{equation} \label{eq:cglb}
\begin{gathered}
    \delta \tau^{}_\text{M}{}^\mu = 0\,,
        \qquad%
    \delta e^{}_\text{M}{}^i = v^i{}_\mu \, \tau^{}_\text{M}{}^\mu, \\[2pt]
    \delta c^{}_4 = \tfrac{1}{3!} \, e^{-\varphi} \, v^i{}_\mu \, e^i \, \tau^\nu \, \tau^\rho \, \tau^\sigma \, \epsilon^\mu{}_{\nu\rho\sigma}\,,  
\end{gathered}
\end{equation}
under which the D3-brane probe truncated at $O(\omega^2)$ is invariant. 
In~\cite{Maskalaniec:2026vlk} an equivalent approach to isolating such a non-Lorentzian sector in supergravity was proposed, where one rescales the string length as $\ell_\text{s} \rightarrow \ell_\text{s} / \sqrt{\omega}$ instead of rescaling $r$. It is inferred in~\cite{Maskalaniec:2026vlk} that other background fields are reparametrized in terms of $\omega$ as 
\begin{equation} \label{eq:bcq}
    B_2 = \omega \, b_2\,, 
        \qquad%
    C_q = \omega^{q/2} \, c_q\,, 
        \quad%
    q \text{ is even}. 
\end{equation}

We now apply the ans\"{a}tze~\eqref{eq:ta} and~\eqref{eq:bcq} to supergravity. We would like to understand at which order in large $\omega$ non-trivial non-Lorentzian dynamics arises. The leading divergence from the Einstein-Hilbert term is expected to be canceled by the RR sector contribution, analogous to how the fine-tuned $C_4$ in~\eqref{eq:ta} cancels the leading divergence of the brane tension in the D3-brane action~\eqref{eq:sdt}.   
Making such cancellation manifest requires an off-shell action, for which Sen's construction motivated by string field theory is useful~\cite{Sen:2015nph, Hull:2023dgp}. The bosonic sector is
\begin{subequations} \label{eq:sensugra}
\begin{align}
    S^{}_\text{IIB} &= \frac{1}{2\kappa^2}\!\int\! \dd^{10}x \sqrt{-G}\, (\mathcal{L}^{}_\text{NS} + \mathcal{L}^{}_\text{R}) + \frac{1}{4\kappa^2} S_\text{Sen}\,, \\
    \mathcal{L}^{}_\text{NS} &= e^{-2\Phi} \Bigl( R + 4 \, \partial^{}_\text{M} \Phi \, \partial^\text{M} \Phi - \tfrac{1}{2} \, \bigl| \dd B^{}_2\bigr|^2 \Bigr), \\
    \mathcal{L}^{}_\text{R} &= - \frac{1}{2} \Bigl( \bigl| \dd C_0 \bigr|^2 + \bigl| \dd C_2 - C_0 \, \dd B_2 \bigr|^2 \Bigr), \\
    S^{}_\text{Sen} &= \int \Bigl[ \tfrac{1}{2} \, \dd P_4 \wedge \bar{\star} \, \dd P_4 - \bigl( \dd P_4 + \Omega_5 \bigr) \wedge Q_5 \notag \\
    & \hspace{2.3cm} + \tfrac{1}{2} \, \tilde{F}_5 \wedge \bar{\star} \tilde{F}_5 - \tfrac{1}{2} \, \Omega_5 \wedge \bar{\star} \, \Omega_5 \Bigr].
\end{align}
\end{subequations}
Here, `$\star$' is the Hodge star with respect to the 10D metric $G_\text{MN}$ and `$\bar{\star}$' with respect to a reference 10D metric in the `shadow' sector on the same (bimetric) manifold~\cite{Hull:2023dgp}. Here, $Q_5 = \bar{\star} \, Q_5$\,, $\Omega_5 = \tfrac{1}{2} \bigl(B_2 \wedge \dd C_2 - C_2 \wedge \dd B_2\bigr)$, 
and~\footnote{We assume that $1 + \bar{\star}\star$ is invertible. This operator becomes degenerate when \emph{e.g.}~$\bar{\star} = - \star$\,,  \emph{i.e.}~the metrics are equal but the orientations are opposite~\cite{Hull:2023dgp}.}
\begin{align}
    \tilde{F}_5 = \bigl( 1 + \bar{\star} \star \bigr)^{-1} \bigl[ Q_5 + (1+\bar{\star}) \, \Omega_5 \bigr].
\end{align}
It follows that $\tilde{F}_5 = \star \tilde{F}_5$\,. When $P_4$ and $Q_5$ are on shell, 
$S_\text{Sen} \rightarrow - \int C_4 \wedge H_3 \wedge F_3$\,,
reproducing the standard Chern-Simons term and $\tilde{F}_5 = \dd C_4 + \Omega_5$\,.
Consistency with \eqref{eq:ta} requires the off-shell expressions
\begin{align}
\begin{split}
    P^{}_4 &= \omega^4 \, e^{-\varphi} \, \tau^0 \wedge \cdots \wedge \tau^3 + \omega^2 \, p^{}_4\,, \\
    Q^{}_5 &= \omega^4 \, \bigl( 1 + \bar{\star} \bigr) \, \dd \bigl( e^{-\varphi} \, \tau^0 \wedge \cdots \wedge \tau^3 \bigr) + \omega^2 \, q^{}_5\,,
\end{split}
\end{align}
with $q^{}_5 = \bar{\star} \, q^{}_5$\,. The reference metric is assumed to be independent of $\omega$. 
Expanding for large $\omega$\,, we find
\begin{align} \label{eq:iibl}
    S^{}_\text{IIB} &= - \frac{\omega^6}{24 \, \kappa^2} \!\! \int \!\! \dd^{10} x \, e \, K^{}_{ijk} \, K^{ijk} + \omega^4 \, S^{}_\text{NL} + O(\omega^2)\,, \notag \\
    K^{}_{ijk} &= \bigl( \dd c^{}_2 - c^{}_0 \, \dd b^{}_2 \bigr)^{}_{ijk} - \tfrac{1}{3!} \, e^{-\varphi} \, \epsilon^{}_{ijk\ell mn} \, h^
{\ell mn}\,,
\end{align}
with $e = \det (\tau^{}_\text{M}{}^\mu \,\, e^{}_\text{M}{}^i)$. Details of $S_\text{NL}$ (`NL' stands for `Non-Lorentzian') are not needed here but given in the End Matter. The $O(\omega^6)$ contribution of the form 
$e^\text{MK} \, e^\text{NL} \, \partial^{}_{[\text{M}} \tau^{}_{\text{N}]}{}^\mu \, \, \partial^{}_{[\text{K}} \tau^{}_{\text{L}]}{}^\nu \, \eta^{}_{\mu\nu}$
from the Ricci scalar in $\mathcal{L}_\text{NS}$ cancels the $O(\omega^6)$ term from $\tilde{F}_5 \wedge \bar{\star} \tilde{F}_5$ in $S_\text{Sen}$~\footnote{This is reminiscent of the cancellation in~\cite{Bergshoeff:2021bmc} in the matrix/non-relativistic string case.}. This cancellation between the gravitational and charge sectors is a result of saturating the BPS bound. Note that $e^\text{MN} = e^\text{M}{}_i \, e^\text{N}{}_i$ with $e^\text{M}{}_i$ an inverse vielbein field. 
Gravitational dynamics arises at $O(\omega^4)$\,, for which to dominate the leading $O(\omega^6)$ order should be restricted to be zero, leading to the constraint $K_{ijk} = 0$\,\footnote{Similar constraints also arise in other decoupling limits for strings~\cite{Bergshoeff:2023ogz} and branes~\cite{Blair:2021waq, Lambert:2024ncn, Bergshoeff:2025grj}.}. 

A static source of $N^{}_3$ D3-branes is described by the action
$\sim \omega^2 N_3 \int c^{}_4$\,.
Varying $c^{}_4$ gives a subleading $O(\omega^2)$ source term in the equation of motion, as long as $N^{}_3 \ll \omega^2$. 
Therefore, truncating at the leading $O(\omega^4)$ order in supergravity, the D3-brane source decouples, and the classical gravity is now approximated by the non-Lorentzian action $S_\text{NL}$\,, supplemented by the constraint $K_{ijk} = 0$ and describing instantaneous gravitational interactions over the flat non-Lorentzian geometry that the D3-branes probe. $S_\text{NL}$ is invariant under the Galilei-like boost~\eqref{eq:cglb}, up to the constraint $K_{ijk} = 0$ (see End Matter), and invariant under an emergent local dilatation symmetry $\tau^\mu \rightarrow \Delta \, \tau^\mu$ and $e^i \rightarrow e^i / \Delta$~\cite{Blair:2024aqz, Bergshoeff:2024ipq}.  

On the other hand, the charge term for $N_7$ static D7-branes is $\omega^4 \, N^{}_7 \int c^{}_8$\,. When $1 \ll N^{}_7 \ll \omega^2$, this sources the IIB theory at $O(\omega^4)$. We infer that backreacting D7-branes in the truncated non-Lorentzian supergravity at $O(\omega^4)$ gives the curved geometry: 
\begin{align} \label{eq:dsbs}
    \tau^\mu &= h^{-\frac{1}{4}} \, \dd x^\mu\,,
        &%
    e^{4,\cdots,7} &= h^{-\frac{1}{4}} \, \dd x^{4,\cdots,7} \,, \\
    c^{}_8 &= \frac{\dd t \wedge \cdots \wedge \dd x^7}{g^{}_\text{s} \, h}\,,
        &%
    e^2_8 + e^2_9 &= \sqrt{h} \, \bigl( \dd r^2 + r^2 \dd\theta^2 \bigr)\,, \notag 
\end{align}
with $c^{}_0 = \frac{N^{}_7 \theta}{2\pi}$ and $e^\varphi = \tfrac{g^{}_\text{s}}{h}$\,. 
Here, $h = 1 + \frac{g_\text{s} N^{}_7}{2\pi} \ln \frac{r^{}_0}{r}$\,, with $r^{}_0$ a large cutoff of $r$. Probe D3-branes moving on the $x^8$--$x^9$ plane at uniform speed $v$ experience an effective potential $\sim v^2 \ln r$ caused by the curved background, associated with the eikonal scattering between attracting D3- and D7-branes~\footnote{See~\cite{Douglas:1996yp, Maskalaniec:2026vlk} for analogous D0-D4 scattering.}.

\vspace{0.5em}\noindent\textbf{\emph{Sending branes to infinity.}} We now push the probe D3-brane to infinity by setting $\omega \rightarrow \infty$. This enforces the $O(\omega^2)$ term in~\eqref{eq:expst} to be zero, which is solved by setting $X^i$ to be constant in $x^\mu$ at the leading order $O(\omega^0)$, \emph{i.e.}~$X^i = x^i + \omega^{-1} \, \xi^i (x^\mu)$\,. In the $\omega \rightarrow \infty$ limit, 
\begin{align} \label{eq:sdt2}
    S^{}_\text{D3} \rightarrow - \frac{1}{2 \, g^{}_\text{s} \, \ell^4_\text{s}} \int \frac{\dd^4 x}{2\pi} \, \Bigl( \partial^\mu \xi^i \, \partial_\mu \xi^i + \tfrac{\ell_\text{s}^4}{2} F^{}_{\mu\nu} F^{\mu\nu} \Bigr)\,,
\end{align}
which is invariant under the transformation $\delta\xi^i = v^i{}_\mu \, x^\mu$ as in~\eqref{eq:gbs}.
From the 10D target space perspective, this is interpreted as a 3-brane generalization of Galilei boost arising from zooming in on the D3-brane, which is BPS, such that the Lorentz symmetry is spontaneously broken.  
Sending a stack of $N^{}_3 (\ll N)$ coinciding D3-branes to infinity naturally gives $\mathcal{N} = 4$ SYM with SU($N^{}_3$) gauge symmetry in the 4D longitudinal Lorentzian sector within the 10D non-Lorentzian flat spacetime~\cite{Blair:2024aqz, Guijosa:2025mwh}.

\vspace{0.5em}\noindent\textbf{\emph{String picture.}} We have shown that, in the large $N$ limit, there is a truncation at $O(\omega^4)$ that decouples D3-branes, with the dynamics approximated by non-Lorentzian gravity. Related non-Lorentzian behavior was shown in~\cite{Blair:2024aqz} to also arise in the regime with $g^{}_\text{s} N \ll 1$\,, where gravitational backreaction is negligible. Dynamics in this corner of string theory is governed by $\mathcal{N} = 4$ SYM on D3-branes. %
The underlying 10D geometry is non-Lorentzian, which can be inferred from the AdS${}_5 \times S^5$ geometry~\eqref{eq:adsg} in the $g^{}_\text{s} N \rightarrow 0$ limit. This defines a $\Omega \equiv r^2 / L^2 \rightarrow \infty$ limit of type IIB superstring theory in background fields~\eqref{eq:adsg}, which gives rise to a 10D non-Lorentzian geometry~\cite{Blair:2024aqz}.
This perspective is complementary to the $r \rightarrow \infty$ limit that we have just discussed. Under both limits, the non-abelian DBI action~\cite{Myers:1999ps} gives perturbative $\mathcal{N} = 4$ SYM, which captures the excitations dominating this regime. 

We now generalize the $\Omega \rightarrow \infty$ limit to arbitrary background fields, in analog of~\eqref{eq:ta}. This will allow us to apply the limit to the full type IIB superstring theory~\footnote{This limit of type IIB superstring theory leads to the so-called \emph{Matrix 3-brane Theory} in~\cite{Blair:2023noj, Gomis:2023eav, Blair:2024aqz}.}, including the supergravity sector~\footnote{See related studies of (super)gravity in \emph{Matrix $p$-brane Theory} using the limiting procedure in~\cite{Lambert:2024ncn, Maskalaniec:2026vlk}.}. 
Using the Newton-Cartan vielbein fields $\tau_\text{M}{}^\mu$ and $e_\text{M}{}^i$, we write
\begin{align} \label{eq:mttl}
\begin{split}
    \dd s^2 &= \dd x^\text{M} \, \dd x^\text{N} \bigl( \Omega \, \tau^{}_\text{MN} + \Omega^{-1} \, e^{}_\text{MN} \bigr)\,, 
		\quad%
	e^\Phi = e^\varphi, \\
    C^{}_4 &= \Omega^2 \, e^{-\varphi} \, \tau^0 \!\wedge \tau^1 \!\wedge \tau^2 \!\wedge \tau^3 + c^{}_4\,,
\end{split}
\end{align}
Plugging~\eqref{eq:mttl} into the off-shell IIB supergravity action~\eqref{eq:sensugra} and then taking the $\Omega \rightarrow \infty$ limit gives $S^{}_\text{IIB} \rightarrow  S^{}_\text{NL}$\,, supplemented by $K_{ijk} = 0$\,, with $S_\text{NL}$ and $K_{ijk}$ defined in~\eqref{eq:iibl}. 
This non-Lorentzian gravity action is pseudo and misses one equation of motion that arises from the $\Omega \rightarrow \infty$ limit of the equation of motion. We continue to have the non-Lorentzian D7-brane solution~\eqref{eq:dsbs}. In addition, backreacting D-instantons smeared in the $x^\mu$ directions leads to a curved background geometry,
\begin{subequations}
\begin{align}
	\tau^\mu &= h^{1/4} \, \dd x^\mu, 
		&%
	e^i &= h^{1/4} \, \dd x^i, 
		\qquad%
	e^\varphi = g^{}_\text{s} \, h, \\
	c_0 &= i/(g^{}_\text{s} \, h)\,, 
		&%
	h &= 1 + \ell^8 / \bigl(r^{}_0 \, r^{}_1 \, r^{}_2 \, r^{}_3 \, \| x^i \|^4 \bigr)\,,
\end{align}
\end{subequations}
on which probe D3-branes experience zero force.

Backreacting a large number of D3-branes in the non-Lorentzian supergravity implies a violation of the foliation preserving condition. This deforms the theory to strings on AdS${}_5 \times S^5$~\cite{Maskalaniec:2026vlk}. This deformation is better understood on the matrix string theory side, which from the worldsheet perspective is a renormalization group flow in the Polyakov formulation of first-quantized non-relativistic string~\cite{Gomis:2019zyu, Gallegos:2019icg, Yan:2021lbe}, from Gomis-Ooguri~\cite{Gomis:2000bd} to the IIB theory~\cite{Blair:2024aqz}. In the Nambu-Goto formulation this is the $T\bar{T}$ deformation~\cite{Blair:2020ops, Blair:2024aqz}. See~\cite{Oling:2022fft, Demulder:2023bux} for reviews. It would be intriguing to go beyond these two extreme regimes and understand better the duality between perturbative SYM and strings on AdS with a small $L$, comparable to the string length (see \emph{e.g.}~\cite{Berkovits:2019ulm, Eberhardt:2019ywk, Gaberdiel:2021qbb}). In this regime the low-energy effective geometry is no longer valid.

\nicesection{Probing Global AdS}

While the Poincar\'{e} patch is convenient for the operator picture of $\mathcal{N} = 4$ SYM, global AdS is useful for the state picture, as the global time corresponds to the time evolution of $\mathcal{N} = 4$ SYM on 3-sphere with radius $L$. Consider the AdS${}_5 \times S^5$ geometry in global coordinates, 
\begin{align} \label{eq:gcb}
    \dd s^2 &= L^2 \Bigl[ - \bigl( \tfrac{r^2}{L^2} + 1 \bigr) \dd t^2 + \tfrac{\dd r^2}{r^2 + L^2} + \tfrac{r^2 \, \dd\Omega^2_3}{L^2} + \dd \Omega^2_5 \Bigr], \\
	C^{}_4 &= \frac{r^4 \sin (2\psi)}{2 \, g^{}_\text{s}} \, \dd t \wedge \dd \psi \wedge \dd\chi^{}_1 \wedge \dd \chi^{}_2 + \text{magnetic dual}\,, \notag 
\end{align}
and $e^\Phi = g^{}_\text{s}$\,. Here, $\dd \Omega^2_3$ is the 3-sphere in AdS${}_5$ and
\begin{align}
\begin{split}
	\dd \Omega^2_5 &= \dd\zeta^2 + \sin^2 \zeta \, \dd\alpha^2 + \cos^2 \zeta \, \dd\omega_3^2\,, \\
	\dd\omega^2_3 &= \dd\theta^2 + \cos^2 \theta \, \dd\phi^2_1 + \sin^2\theta \, \dd\phi^2_2\,.
\end{split}
\end{align}
Introduce the unit vector $n^i$, $i = 4,\cdots,9$ on $S^5$, satisfying $n_i^2 = 1$ and $\dd n^i \, \dd n^i = \dd\Omega_5^2$\,. We zoom in on the region close to the conformal boundary by redefining $r \equiv \omega \, L \, \rho$ at large $\omega$\,. We further define 
\begin{subequations}
\begin{align}
    Y^i &= \rho \, n^i\,, 
        &%
    & \gamma^{}_{\mu\nu} \, \dd x^\mu \, \dd x^\nu = - \dd t^2 + \dd\Omega_3^2\,, \\
    u^{}_\mu &= (1,0,0,0),
        &%
    & U^{}_{\mu\nu} = \partial^{}_\mu Y^i \, \partial^{}_\nu Y^i - Y^{2} \, u^{}_\mu \, u^{}_\nu\,.
\end{align}
\end{subequations}
The 10D metric becomes
\begin{align} \label{eq:dsl}
    \frac{\dd s^2}{L^2} = \omega^2 \rho^2 \, \gamma^{}_{\mu\nu} \, \dd x^\mu \, \dd x^\nu + \tfrac{\dd Y^2}{\rho^2} -  \dd t^2 + O(\omega^{-2})\,.
\end{align}
Later we will see that `$-  \dd t^2$' is canceled in a rotating frame, and~\eqref{eq:dsl} asymptotes a non-Lorentzian geometry at large $\omega$\,. The leading-order gravitational dynamics is described by~\eqref{eq:iibl} but now on $(\mathbb{R} \times S^3) \times \mathbb{R}^6$\,, encoded by the non-Lorentzian geometric data $\tau^\mu \tau^\nu \eta^{}_{\mu\nu} = -\dd t^2 + \dd \Omega_3^2$ and $e^i e^i = \dd \rho^2 + \rho^2 \, \dd \Omega_5^2$\,.
The dependence on $\rho$ dropped out due to the emergent dilatation symmetry.  

We now probe the large $\omega$ region by a single D3-brane. Expanding its DBI action for large $\omega$ gives
\begin{align}
    S = & - \frac{N_3}{4 \pi^2} \int \dd^4 x \, \sqrt{-\gamma} \, \Bigl( \omega^2 \, U \! + \tfrac{U^2 - 2 U^{\mu\nu} U_{\mu\nu} - 4 \, \rho^2 \partial_\mu \rho \partial^\mu \rho}{4 \, \rho^4} \Bigr) \notag \\
    & - \frac{N_3}{2 \lambda^{}_\text{t}} \int \dd^4 x \, \sqrt{-\gamma} \, F^{\mu\nu} \, F^{}_{\mu\nu} + O\bigl( \omega^{-2} \bigr)\,,
\end{align}
with $\lambda^{}_\text{t} = 4\pi g^{}_\text{s} N$ the 't Hooft coupling, $U = \gamma^{\mu\nu} U_{\mu\nu}$\,, and indices raised by $\gamma^{\mu\nu}$. The theory develops a confining potential $\omega^2 \, U$, which prevents the brane from probing the regime close to the conformal boundary.
This is because a static solution is non-BPS. In contrast, a BPS configuration necessarily involves rotating branes, in which case near-BPS gapless modes arise.

As an example, we focus on the SU(2) dual giant gravitons with $\phi^{}_1 = t + \varphi^{}_1$ and $\phi^{}_2 = t + \varphi^{}_2$\,, \emph{i.e.}~the probe branes are rotating in $S^5$ on the $Y^4$-$Y^5$ and $Y^6$-$Y^7$ planes. We switch to the reference frame where the D3-branes are static via the change of variables $(Y^8, Y^9) = (y^8, y^9)$ and
\begin{align}
    \bigl( Y^4 + i \, Y^5, \, Y^6 + i \, Y^7 \bigr) = \bigl( y^4 + i \, y^5, \, y^6 + i \, y^7 \bigr) \, e^{i t}.
\end{align}
The Hamiltonian still diverges as
\begin{align}
    H \sim \omega^2 \, \bigl( \dot{y}^2 + g^{ab} \, \partial^{}_a y^i \, \partial^{}_b y^i + y^2_8 + y^2_9 \bigr) + O\bigl(\omega^0\bigr), 
\end{align}
with $\dd \Omega_3^2 = g^{}_{ab} \, \dd x^a \, \dd x^b$, $a = 1,2,3$. Sending the D3-branes to the conformal boundary forces $y^i = y^i_0 + \omega^{-1} \, \xi^i$, with $y^{4}_0, \cdots\!, y^7_0$ constant and $y^{8}_0 = y^9_0 = 0$\,. Promoting to the non-abelian case by taking the $\omega \rightarrow \infty$ limit of the Myers's action~\cite{Myers:1999ps} gives
\begin{align} \label{eq:ssccp}
    & S = \frac{N_3}{4\pi^2} \int \dd^4 x \sqrt{g} \, \text{Tr} \Bigl\{ D_t \xi^i D_t \xi^i - g^{ab} D^{}_a \xi^i D^{}_b \xi^i \notag \\
    & \quad + 4 \bigl( \xi^{[4} D_t \xi^{5]} + \xi^{[6} D_t \xi^{7]} \bigr) - \xi^2_8 - \xi^2_9 + \tfrac{\lambda^{}_\text{t}}{8\pi^2} \bigl[ \xi^i, \xi^j \bigr]^2 \Bigr\} \notag \\
    & \quad - \frac{N_3}{2 \lambda^{}_\text{t}} \int \dd^4 x \, \sqrt{-\gamma} \, \text{Tr} \bigl( F^{\mu\nu} F^{}_{\mu\nu} \bigr)\,,
\end{align}
with $F_{\mu\nu} = 2 \, \p_{[\mu} A_{\nu]} - i \, [A_\mu, A_\nu]$ and $D_{\mu} = \p_\mu - i \, [A_\mu\,,\cdot\,]$\,. 
Denoting the large angular momenta as $J_1$ on the $Y^4$-$Y^5$ plane and $J_2$ on the $Y^6$-$Y^7$ plane, the effective Hamiltonian associated with~\eqref{eq:ssccp} is $E^{}_\text{eff} \equiv E - J_1 - J_2 = O(\omega^{0})$\,, with $E$ the divergent energy in the original frame without rotation. This is $\mathcal{N} = 4$ SYM on 3-sphere measured in a time coordinate conjugate to $E^{}_\text{eff}$\,.   

\vspace{0.5em}\noindent\textbf{\emph{BPS corners.}} The energy spectrum of $\mathcal{N} = 4$ SYM on a 3-sphere contains an infinite tower of Kaluza-Klein (KK) modes. We now zoom in on the near-BPS 
modes that are gapless, by using a small $\epsilon$ to parametrize the closeness to the BPS condition, with $E - J_1 - J_2 = \epsilon \, \bar{E}^{}_\text{eff}$\,. In the $\epsilon \rightarrow 0$ limit, the BPS bound is saturated. Since $t$ is a global time, this is equivalent to rescaling $t = \tau / \epsilon$ and accordingly $A_t = \epsilon \, A_\tau$. Alternatively, we can think of this limit as shrinking the 3-sphere, such that all KK modes decouple. 
Since we have already reached the conformal boundary where the gravitational sector decouples, it is possible to  further take $\lambda^{}_\text{t} = \epsilon \, \bar{\lambda}^{}_\text{eff}$ to asymptote zero such that $\bar{\lambda}_{\text{eff}}$ is kept fixed and non-trivial interactions still survive.
Applying the $\epsilon \rightarrow 0$ limit to~\eqref{eq:ssccp} enforces that $D_a \xi^i = \xi^8 = \xi^9 = F_{ab} = 0$\,. 
This is the SU(2) SMT limit proposed in~\cite{Harmark:2007px,Harmark:2014mpa} with $J = J_1 + J_2$,
\begin{align}
    E - J \rightarrow 0\,,
        \quad\,\,%
    \lambda^{}_\text{t} \rightarrow 0\,,
        \quad\,\,%
    E^{}_\text{SMT} \equiv \frac{E - J}{\lambda^{}_\text{t}} \text{ fixed.}
\end{align}
In the gauge $A_a = 0$\,, the action reduces to 
\begin{align}
    S \rightarrow & \, 2 \, N_3 \! \int \! \dd\tau \, \text{Tr} \left( \xi^{[4} D_\tau \xi^{5]} + \xi^{[6} D_\tau \xi^{7]} + \frac{\bar{\lambda}_\text{eff}}{32\pi^2} \bigl[ \xi^i, \xi^j \bigr]^2 \right) \notag \\
    &  + \frac{N_3}{\bar{\lambda}_\text{eff}} \int \dd\tau \, \dd^3 x \, \sqrt{g} \, \text{Tr} \bigl( g^{ab} \, \p^{}_a A^{}_\tau \, \p^{}_b A^{}_\tau \bigr). 
\end{align}
Varying $A_\tau$ gives $\Delta A_\tau \sim [\xi^4, \xi^5] + [\xi^6, \xi^7]$\,, integrating which over the 3-sphere imposes the Gauss constraint
\begin{align}
    \bigl[\xi^4, \xi^5\bigr] + \bigl[\xi^6, \xi^7\bigr] = 0\,. 
\end{align}
Here, $(\xi^4, \xi^5)$ and $(\xi^6, \xi^7)$ form canonical conjugate pairs, respectively~\cite{Harmark:2016cjq,Harmark:2026dry}. 
The SU(2) SMT Hamiltonian is~\cite{Harmark:2016cjq,Harmark:2026dry} 
\begin{align}
    E^{}_\text{SMT} = - \frac{N_3}{16\pi^2} \, \text{Tr} \Bigl( \bigl[\xi^i, \xi^j\bigr] \, \bigl[\xi^i, \xi^j\bigr] \Bigr)\,.
\end{align}
The ground state is $\frac{1}{4}$-BPS~\cite{Mateos:2003de}. The same operator $E^{}_\text{SMT}$ also arises as the lowest-order quantum correction to the dilatation operator~\cite{Beisert:2003jj,Beisert:2003tq,Harmark:2007px}. Kinetic terms in~\cite{Harmark:2016cjq} arise in a different reference frame with $J \rightarrow (1 + \frac{\epsilon}{\omega^{2}}) J$\,. 
Following our new geometric method, other SMT corners can also be systematically derived, with a full geometric classification of near-BPS SMT corners left  for future work.  
While on the Poincar\'{e} patch $\mathcal{N} = 4$ SYM on D3-branes is obtained after pushing the branes to the conformal boundary, the gapless modes are described by SMT when pushing rotating D-branes to the conformal boundary of global AdS. 

\nicesection{Outlook} 

In this Letter we studied far-zones close to the conformal boundary of AdS${}_5 \times S^5$, and revealed their non-Lorentzian geometric nature by using probe branes and supergravity. The non-Lorentzian behaviors are geometric manifestations of the BPS properties of the brane configurations. An analysis of the non-Lorentzian supergravity sector using Sen's IIB action has been initiated. It would be interesting to further analyze the dynamics in this non-Lorentzian supergravity in the future. It is also interesting to extend our analysis to small $\omega$ regimes in the classical gravity description, where non-Lorentzian structure is Carroll-like~\cite{Maskalaniec:2026vlk, Blair:2025nno, Argandona:2025jhg}. These more exotic regimes are close to black brane horizons, and may capture certain thermal behaviors at finite temperature. 

On global AdS, pushing the D3-branes to the conformal boundary retains gapless modes in near-BPS corners with lower supersymmetry. The D3-branes acquire large angular momenta and are (dual) giant gravitons. Our geometric construction allows for a systematic classification of such near-BPS corners,
building on the recent work~\cite{Harmark:2026dry} on SMT, which identifies the non-Lorentzian geometry in the T-dual frame. Our method can provide a useful local quantum field theoretic description (whose study was initiated in~\cite{Baiguera:2020jgy,Auzzi:2026gan}) of the previous formulation of SMT in terms of creation and annihilation operators~\cite{Harmark:2019zkn,Baiguera:2020jgy,Baiguera:2020mgk,Baiguera:2021hky,Baiguera:2022pll,Baiguera:2023fus}. This approach may further help the microstate counting in BPS black holes~\cite{Gutowski:2004yv, Kunduri:2006ek} 
and connect to the fortuitous state analysis in the operator formalism~\cite{Chang:2024zqi}. 

While excitations that can reach the conformal boundary are realized by local operators, the trapped ones may obstruct boundary reconstruction from local operators~\cite{Hamilton:2005ju,Bousso:2012mh,Leichenauer:2013kaa}. In this regard, SMT may help organize the corresponding boundary local operators.

Last but not the least, it is natural to extend our analysis to other examples of AdS/CFT, such as AdS${}_4$/CFT${}_3$ with ABJM on M2-branes, which promise a less-studied arena of controllable near-BPS corners in 3D superconformal field theories. 

\vspace{3mm}

\noindent 
{\bf Acknowledgments:} We thank Ivano Basile, Jelle Hartong, Chris Hull, Niels Obers, Liam Pflughaupt, and Utku Zorba for useful discussions. 
All the concepts, text and computations of the paper are due to the authors. ChatGPT-6.2 Astra and Wolfram Mathematica were used to check some of the computations.
S.B. is supported by the INFN grant \textit{Holographic dualities, quantum information and gravity} and the ERC Consolidator grant (number:~101125449/acronym:QComplexity).
Y.L. is supported by National Natural Science Foundation of China (NSFC) No.12305081, 12675089 and the international collaboration grant between NSFC and Royal Society No.W2421035.
Z.Y. is supported by the Villum Young Investigator Programme under project No.~71589. S.B. and Z.Y. are also supported by Olle Engkvists Stiftelse project Grant 234-0342. The Center of Gravity is a Center of Excellence funded by the Danish National Research Foundation under grant No.~184. 

\bibliography{nlgac}

\onecolumngrid

\setcounter{equation}{0}

\clearpage

\vspace{0.4cm}
\noindent
\begin{center}
    \large \textbf{End Matter}
\end{center}
\label{EndMatter} 

\quad

We record further details of the supergravity calculation, while a more complete treatment will be discussed in~\cite{mptsugra}. The $O(\omega^4)$ order term $S^{}_\text{NL}$ in~\eqref{eq:iibl} is given below:
\begin{align}
\begin{split}
    S^{}_\text{NL} &= \frac{1}{2\kappa^2} \int \dd^{10} x \, e \, \biggl\{ e^{-2\varphi} \, \Bigl[ e^\text{M}{}_i \, e^\text{N}{}_i \, r^{}_\text{MN} - 2 \, \tau^{}_{i\mu\nu} \, \bigl( \tau^{}_i{}^{\mu\nu} + \tau^{}_i{}^{\nu\mu} \bigr) + 6 \, \tau^{}_{i\mu}{}^\mu \, \tau^{}_{i\nu}{}^\nu - 10 \, \tau^{}_{i\mu}{}^\mu \, \varphi^{}_i + \tfrac{9}{2} \, \varphi^{}_i \, \varphi^{}_i - \tfrac{1}{4} \, h^{}_{\mu ij} \, h^\mu{}^{}_{ij} \Bigr] \\
    & \hspace{3cm} + \tfrac{1}{12} \, \epsilon^{\mu\nu\rho\sigma} \, \Bigl[ e^{-\varphi} \, \bigl( \tilde{f}^{}_5 + k^{}_5 \bigr){}^{\phantom{\dagger}}_{\mu\nu\rho ij} \, \tau^{\phantom{\dagger}}_{ij\sigma} - \tfrac{1}{48} \, \epsilon^{}_{ijk\ell mn} \, \bigl( \tilde{f}^{}_{\mu\nu\rho ij} \, k^{}_{\sigma k\ell mn} + \tfrac{1}{10} \, \tilde{f}^{}_{\mu\nu\rho\sigma i} \, k^{}_{jk\ell mn} \bigr) \Big] \\
    & \hspace{3cm} - \tfrac{1}{2} \, f^{}_i \, f^{}_i - \tfrac{1}{4} \, \tilde{f}^{}_{\mu ij} \, \tilde{f}^{\mu}{}_{ij} - \tfrac{1}{24} \, \tilde{f}^{}_{\mu\nu ijk} \, k^{\mu\nu}{}^{}_{ijk} \biggr\} \\
    & \quad + \frac{1}{4\kappa^2} \int \Bigl[ \tfrac{1}{2} \bigl( \dd p^{}_4 - q^{}_5 \bigr) \wedge \bar{\star} \bigl( \dd p^{}_4 - q^{}_5 \bigr) + \tfrac{1}{2} \, q^{}_5 \wedge \Omega^{}_5 \Bigr]\,, 
\end{split}
\end{align}
where $h_3 = \dd b_2$ and
\begin{subequations}
\begin{align}
    \tau^{}_{i\mu}{}^\nu &= e^\text{M}{}^{}_i \, \tau^\text{N}{}^{}_\mu \, \p^{}_{[\text{M}} \tau^{}_{\text{N}]}{}^\nu\,,
        &%
    \varphi^{}_i &= e^\text{M}{}^{}_i \, \p^{}_\text{M} \varphi\,, 
        &%
    k^{}_5 &= \tfrac{1}{2} \, q^{}_5 + \Omega^{}_5\,, \\[4pt]
    h^{}_{\mu ij} &= \tau^\text{M}{}^{}_\mu \, e^\text{N}{}^{}_i \, e^\text{L}{}^{}_j \, h^{}_\text{MNL}\,,
        &%
    f^{}_i &= e^\text{M}{}^{}_i \, \partial^{}_\text{M} c^{}_0\,,
        &%
    \tilde{f}^{}_{ij\mu} &= e^\text{M}{}^{}_i \, e^\text{N}{}^{}_j \, \tau^\text{L}{}^{}_\mu \, \bigl( \dd c^{}_2 - c^{}_0 \, h^{}_3 \bigr)^{}_\text{MNL}\,.
\end{align}
\end{subequations}
The inverse vielbein fields $\tau^\text{M}{}_\mu$ and $e^\text{M}{}_i$ are defined via the orthogonality conditions,
\begin{align}
    \tau^\text{M}{}^{}_\mu \, \tau^{}_\text{M}{}^\nu = \delta^\nu_\mu\,, 
        \qquad%
    e^\text{M}{}^{}_i \, e^{}_\text{M}{}^j = \delta^j_i\,,
        \qquad%
    \tau^\text{M}{}^{}_\mu \, e^{}_\text{M}{}^i = 0\,,
        \qquad%
    e^\text{M}{}^{}_i \, \tau^{}_\text{M}{}^\mu = 0\,,
        \qquad%
    \tau^{}_\text{M}{}^\mu \, \tau^\text{N}{}^{}_\mu + e^{}_\text{M}{}^i \, e^\text{N}{}^{}_i = \delta^\text{N}_\text{M}\,.
\end{align}
Recall that $q^{}_5 = \bar{\star} \, q^{}_5$\,. Moreover, $\tilde{f}^{}_5$ satisfies $\bigl( 1 + \bar{\star} \bigr) \tilde{f}^{}_5 = q^{}_5 + \bigl( 1 + \bar{\star} \bigr) \Omega^{}_5$ and
\begin{align}
    \tilde{f}^{}_{ijk\ell m} = 0\,,
        \qquad%
    \tilde{f}^{}_{\mu ijk\ell} = e^{-\varphi} \, \epsilon^{}_{ijk\ell mn} \, \tau^{}_{mn\mu}\,,
        \qquad%
    \tilde{f}^{}_{\mu\nu ijk} = - \tfrac{1}{2! \, 3!} \, \epsilon^{ijk\ell mn} \, \epsilon^{}_{\mu\nu}{}^{\rho\sigma} \, \tilde{f}^{}_{\rho\sigma\ell mn}\,.
\end{align}
The indices of $\tilde{f}^{}_5$ and $\tau^{}_\text{MN}{}^\mu$ are projected to be the flat ones by using $\tau^\text{M}{}_{\mu}$ and $e^\text{M}{}_i$\,. The Levi-Civita symbols are defined via $\epsilon^{}_{0123} = \epsilon^{}_{456789} = 1$\,. 
We have also introduced a generalized Ricci tensor
\begin{align}
    r^{}_\text{MN} = \p^{}_\text{L} \gamma^\text{L}{}^{}_\text{MN} - \p^{}_\text{N} \gamma^\text{L}{}^{}_\text{LM} + \gamma^\text{L}{}^{}_\text{LK} \, \gamma^\text{K}{}^{}_\text{NM} - \gamma^\text{L}{}^{}_\text{NK} \, \gamma^\text{K}{}^{}_\text{LM}\,,
\end{align}
with the Christoffel symbol,
\begin{align}
    \gamma^\text{L}{}^{}_\text{MN} = \tau^\text{L}{}^{}_\mu \, \p^{}_\text{M} \tau^{}_\text{N}{}^\mu + \tfrac{1}{2} \, e^\text{LK} \, \bigl( \p^{}_\text{M} e^{}_\text{NK} + \p^{}_\text{N} e^{}_\text{MK} - \p^{}_\text{K} e^{}_\text{MN} \bigr)\,,
\end{align}
which contains an antisymmetric part and solves the compatibility conditions
$\nabla^{}_{\!\text{M}} \tau^{}_\text{NL} = 0$ and $\nabla^{}_{\!\text{M}} e^\text{NL} = 0$\,, with $\tau^{}_\text{MN} = \tau^{}_\text{M}{}^\mu \, \tau^{}_\text{N}{}^\nu \, \eta^{}_{\mu\nu}$\,. See~\cite{Bergshoeff:2024ipq} for useful covariant ingredients in related $p$-brane non-Lorentzian gravities. 

The 3-brane boost transformation~\eqref{eq:cglb} is now supplemented further by $\delta p^{}_4 = \delta c^{}_4$\,, $\delta q^{}_5 = ( 1 + \bar{\star} ) \, \dd ( \delta c^{}_4 )$\,, and $\delta \tilde{f}^{}_5 = \dd ( \delta c^{}_4 )$\,. The action~\eqref{eq:iibl} truncated at the order $O(\omega^4)$ should be invariant under this boost symmetry. As expected, $S_\text{NL}$ transforms as
\begin{align} \label{eq:dbsnl}
    \delta S^{}_\text{NL} = \frac{1}{4\kappa^2} \int \dd^{10} x \, e \, v^{}_i{}^{\mu} \Bigl( \tilde{f}^{}_{\mu jk} \, K^{}_{ijk} + \tfrac{1}{3!} \, e^{-\varphi} \, \epsilon^{}_{ijk\ell mn} \, h^{}_{\mu jk} \, K^{}_{\ell mn} \Bigr)\,. 
\end{align}
In the truncated theory at $O(\omega^4)$\,, $\delta S^{}_\text{NL}$ vanishes once the constraint $K_{ijk} = 0$ is imposed, with $K_{ijk}$ given in~\eqref{eq:iibl}. This constraint is required due to the presence of the $O(\omega^6)$ term in the action~\eqref{eq:iibl}. 
The same boost transformation can be more readily derived from the Lorentz invariance of the original IIB theory, which implies that~\eqref{eq:dbsnl} has to cancel the subleading boost transformation $\delta e^\text{M}{}^{}_i = \omega^{-2} \, v^{}_i{}^{\mu} \, \tau^\text{M}{}^{}_\mu + O(\omega^{-4})$ of the $O(\omega^6)$ term $K_{ijk} \, K_{ijk}$ in~\eqref{eq:iibl}. 

Using the Hubbard-Stratonovich transformation, we write~\eqref{eq:iibl} in terms of an anti-symmetric auxiliary field $\lambda^{}_{ijk}$ as 
\begin{align} \label{eq:bars}
    S = \omega^4 \, \bar{S}^{}_\text{NL} + \frac{3 \, \omega^2}{2 \, \kappa^2} \int \dd^{10} x \, e \, \lambda^{}_{ijk} \, \lambda^{}_{ijk} + O\bigl(\omega^{2}\bigr)\,,
        \qquad%
    \bar{S}^{}_\text{NL} = S^{}_\text{NL} + \frac{1}{2\kappa^2} \int \dd^{10} x \, e \, \lambda^{}_{ijk} \, K^{}_{ijk}\,.
\end{align}
Truncating at $O(\omega^4)$ then gives an off-shell boost-invariant action $\bar{S}_\text{NL}$\,, with the 3-brane Galilei boost~\eqref{eq:cglb} now extended to include a non-trivial transformation of the Lagrange multiplier $\lambda^{}_{ijk}$\,,
\begin{align}
    \delta \lambda^{}_{ijk} = - \tfrac{1}{2} \Bigl( \tilde{f}^{}_{\mu {[ij}} \, v^{}_{k]}{}^\mu - \tfrac{1}{3!} \, e^{-\varphi} \, \epsilon^{}_{ijk \ell mn} \, h^{}_{\mu mn} \, v^{}_\ell{}^\mu \Bigr)\,.
\end{align}
The extended action $\bar{S}_\text{NL}$ in Eq.~\eqref{eq:bars} automatically incorporates the constraint $K_{ijk} = 0$\,.

\noindent 

\end{document}